\documentclass[12pt]{article}
\usepackage{xcolor}
\usepackage[backend=biber,style=phys,sorting=none,biblabel=brackets,eprint=true,doi=true,url=false]{biblatex}
\DeclareSourcemap{\maps[datatype=bibtex]{\map{\step[fieldset=primaryclass, null]}}}
\usepackage{graphicx}
\usepackage{epsfig}
\usepackage{amssymb}
\usepackage{subfigure}
\usepackage{amsmath}

\evensidemargin - .5truecm
\allowdisplaybreaks[1]

\usepackage[T1]{fontenc}
\usepackage{graphicx}
\usepackage{booktabs}
\usepackage{amsmath}
\usepackage[]{hyperref}
\graphicspath{{figures/}}

\newcommand{\ep}{\epsilon}
\newcommand{\gE}{\gamma_E}

\newcommand{\DY}{\mathrm{DY}}
\newcommand{\dd}{\mathrm d}

\newcommand{\incl}{\mathrm{incl}}
\newcommand{\corr}{\mathrm{corr}}
\newcommand{\nb}{\bar n}
\newcommand{\CF}{C_F}
\newcommand{\CA}{C_A}
\newcommand{\TF}{T_F}
\newcommand{\nf}{n_f}

\begin{document}

\begin{titlepage}
\nopagebreak
\begin{flushright}
ZU-TH 57/26 \\
\end{flushright}
\renewcommand{\thefootnote}{\fnsymbol{footnote}}
\vskip 2cm

\vspace*{1cm}
\begin{center}
{\Large \bf
  The $C$-parameter at high precision
  in QCD:\\[0.1cm]
 from the two-jet region to the Sudakov shoulder\\[0.1cm]
}
\end{center}

\par \vspace{1.5mm}
\begin{center}
  \!\!\!\!{\bf Ugo Giuseppe Aglietti${}^{(a)}$},  {\bf Giancarlo Ferrera${}^{(b)}$}, {\bf  Wan-Li Ju${}^{(c,d,e,f)}$} and {\bf  Jiahao Miao${}^{(g)}$\!\!\!\!}
\vspace{5mm}

${}^{(a)}$
Dipartimento di Fisica, Universit\`a di Roma ``La Sapienza'' and\\ INFN, Sezione di Roma
I-00185 Rome, Italy\\\vspace{1mm}

${}^{(b)}$
Dipartimento di Fisica, Universit\`a di Milano, and\\
INFN, Sezione di Milano,
I-20133 Milan, Italy\\\vspace{1mm}

${}^{(c)}$
 Department of Physics, Hebei University, Baoding, 071002, China

${}^{(d)}$
Hebei Key Laboratory of High-precision Computation and Application of Quantum Field Theory, Baoding, 071002, China

${}^{(e)}$
Hebei Research Center of the Basic Discipline for Computational Physics, Baoding, 071002, China

${}^{(f)}$
Department of Physics, University of Alberta, Edmonton AB T6G 2J1, Canada

${}^{(g)}$
Physik Institut, Universit\"at Z\"urich, Winterthurerstrasse 190, 8057 Z\"urich, Switzerland

\end{center}

\vspace{.5cm}

\par %
\begin{center} {\large \bf Abstract} \end{center}
\begin{quote}
\pretolerance 10000

We present a high-precision QCD calculation of the $C$-parameter distribution in electron-positron annihilation.
We compute the previously unknown three-loop soft constant,
which allows us to perform full N$^3$LL resummation in Laplace
space for the two-jet region.
We also introduce a novel resummation formula for the Sudakov
shoulder, which ensures continuity of the distribution, and
apply it at NNLL accuracy.
Both resummations are matched to the NNLO fixed-order calculation.
Including a two-parameter model of hadronisation effects, we obtain excellent agreement with LEP and SLD data over the full kinematic range using a value of the
strong coupling $\alpha_S(m_Z)$ consistent with the world average.

\vskip .4cm

\vfill\end{quote}

\begin{flushleft}
December 2026
\vspace*{-1cm}
\end{flushleft}
\end{titlepage}

\renewcommand{\thefootnote}{\fnsymbol{footnote}}

\newpage

Precision studies of event-shape distributions in $e^+e^-$ annihilation provide stringent tests of QCD and play a crucial role in determining the strong coupling $\alpha_S$.
Among them, the $C$-parameter~\cite{Parisi:1978eg,Donoghue:1979vi} is particularly interesting, both for its phenomenological relevance and for its rich perturbative structure.
Experimentally, the $C$-parameter has been extensively measured at PETRA~\cite{Biebel:1999zt,MovillaFernandez:2001ed}, LEP~\cite{ALEPH:2003obs,DELPHI:1996sen,DELPHI:2003yqh,L3:1992nwf,L3:2004cdh,OPAL:2004wof}, and SLD~\cite{SLD:1994idb}.
Its fixed-order distribution in QCD is known through $\mathcal O(\alpha_S^3)$~\cite{Ellis:1980wv,GehrmannDeRidder:2007hr,GehrmannDeRidder:2014hxk,Weinzierl:2009ms,DelDuca:2016ily,Huss:2025nlt}
and exhibits two singular regions associated with soft and collinear radiation.
In the two-jet limit, $C\to 0$, multiple emissions generate large infrared (or Sudakov) logarithms.
At the kinematic boundary for three massless partons $C=3/4$, the fixed-order distribution develops a second logarithmic structure, known as the Sudakov shoulder~\cite{Catani:1997xc}.
A reliable perturbative description over the full kinematic range requires the resummation of both classes of logarithms.
The resummation of Sudakov logarithms in such regions was first developed in QCD~\cite{Catani:1992ua,Catani:1997xc,Catani:1998sf,Gardi:2003iv,Banfi:2014sua} and, more recently, reformulated using effective-theory approaches~\cite{Becher:2008cf,Hoang:2014wka,Bhattacharya:2022dtm,Bhattacharya:2023qet,Schwartz:2026cps}.
Determinations of $\alpha_S$ from the $C$-parameter have yielded values significantly below the world average~\cite{Hoang:2015hka}. The impact of non-perturbative corrections and theoretical uncertainties on event-shape determinations of $\alpha_S$ has been investigated in several subsequent studies~\cite{Luisoni:2020efy,Caola:2022vea,Nason:2023asn,Nason:2025qlx}.

Recently, we have studied the thrust distribution, which shares a similar infrared structure with the $C$-parameter in the two-jet limit, using a different approach to Sudakov resummation~\cite{Aglietti:2025pqa}. We performed the resummation in Laplace space, where the kinematic constraints on multiple emissions factorise and the Sudakov logarithms exponentiate, retaining the numerical inverse transform rather than relying on its truncated momentum-space expansion. We showed that this distinction has a significant numerical impact, beyond the uncertainties estimated by conventional scale variations. Our N$^3$LL+NNLO analysis also yielded a determination of $\alpha_S$ in agreement with the world average~\cite{PDG:2024}.

These findings have stimulated further investigations of event shapes, particularly concerning resummation prescriptions and their associated theoretical uncertainties~\cite{Aglietti:2025ezs,Cacciari:2025xoo,Buonocore:2026kgu,Badea:2026ntr}.
The extension of our approach at the same accuracy to the $C$-parameter is therefore particularly interesting but it requires a new theoretical ingredient:
the previously unknown three-loop soft-function constant, which had so far only been estimated~\cite{Hoang:2014wka}.
In this Letter, we compute this constant, thereby achieving the first complete N$^3$LL resummation of the $C$-parameter distribution in the two-jet region. We also introduce a new NNLL resummation formula for the Sudakov shoulder at $C=3/4$, ensuring continuity of the distribution. By combining both resummations with the NNLO fixed-order calculation and a simple model of hadronisation effects, we obtain a unified description of the $C$-parameter distribution over the full kinematic range, in excellent agreement with LEP and SLD data for a value of $\alpha_S$ consistent with the world average.

The $C$-parameter, for massless final-state particles, is defined as~\cite{Parisi:1978eg,Donoghue:1979vi}
\begin{equation}
C=3-\frac{3}{2}\sum_{i,j}
\frac{(p_i\cdot p_j)^2}
{(p_i\cdot q)(p_j\cdot q)}\,,
\end{equation}
where $q$ is the total incoming momentum of the $e^+e^-$ pair and the sum runs over all final-state particles.
In the two-jet limit, $C\to 0$, the perturbative expansion of the distribution contains large logarithmic corrections of infrared (soft and/or collinear) origin, which must be resummed to all orders.

The cumulative distribution, for $C<3/4$, can be written in a factorized form as:
\begin{equation}
R(C,\alpha_S)
=\frac{1}{\sigma}\int_0^C dC'\,
\frac{d\sigma}{dC'}
=K(\alpha_S)\,\Sigma(C,\alpha_S)
+D(C,\alpha_S)\,,
\label{eq:cumulative}
\end{equation}
where $\sigma$ is the total hadronic cross section and $\alpha_S\equiv\alpha_S(\mu_R^2)$, with $\mu_R$  denoting the renormalization scale of the order of the hard scale $Q=\sqrt{q^2}$. The coefficient function
\begin{equation}
K(\alpha_S)=1+\sum_{n=1}^{\infty}
\left(\frac{\alpha_S}{\pi}\right)^n K_n
\end{equation}
contains the contributions that remain constant as $C\to 0$, whereas $\Sigma(C,\alpha_S)$ is
the resummed form factor controlling the logarithmically enhanced terms. The remainder
\begin{equation}
D(C,\alpha_S)=
\sum_{n=1}^{\infty}
\left(\frac{\alpha_S}{\pi}\right)^n D_n(C)
\end{equation}
contains the non-singular contributions and vanishes in the two-jet limit.

We perform the resummation of the large logarithms for $C\to 0$, in the conjugate Laplace ($N$-moment) space, where the kinematic constraints on multiple emissions factorise, and infrared logarithms do exponentiate.
The resummed form factor is then obtained by numerical inverse Laplace transformation,
\begin{equation}
\Sigma(C,\alpha_S)=
\int_\Gamma\frac{dN}{2\pi iN}\,
e^{NC/6}\,
\exp\left\{\mathcal F_N(\alpha_S)\right\},
\label{eq:resummation}
\end{equation}
where $N$ is conjugate to $C/6$. In the Laplace space the exponent of the form factor takes the form~\cite{Catani:1992ua}
\begin{equation}\label{eq:exponent}
\mathcal F_N(\alpha_S)=-2\int_{N_0/N}^1\frac{du}{u}
\left[
\int_{u^2Q^2}^{uQ^2}\frac{dk^2}{k^2}
A(\alpha_S(k^2))
+\frac12 B(\alpha_S(uQ^2))
\right],
\end{equation}
where $N_0=e^{-\gamma_E}$ and
$A(\alpha_S)=\sum_{n=1}^\infty(\alpha_S/\pi)^n A_n$,
$B(\alpha_S)=\sum_{n=1}^\infty(\alpha_S/\pi)^n B_n$.
Introducing the logarithmic variable $L=\ln N$ and denoting $\lambda=\alpha_S b_0L$, with
$b_0=(33-2n_f)/(12\pi)$ the first order coefficient of the QCD $\beta$ function, the {\itshape exponent}
$\mathcal F_N(\alpha_S)$ can be finally organised in a customary expansion in powers of
$\alpha_S$
\begin{equation}\label{eq:logexp}
\mathcal F_N(\alpha_S)
=Lf_1(\lambda)+f_2(\lambda)
+\frac{\alpha_S}{\pi}f_3(\lambda)
+\left(\frac{\alpha_S}{\pi}\right)^2f_4(\lambda)
+\left(\frac{\alpha_S}{\pi}\right)^3f_5(\lambda)
+\cdots.
\end{equation}
The functions $f_1,\ldots,f_5$ resum the LL through N$^4$LL contributions, respectively. The normalization $f_i(0)=0$ is imposed for $i\ge3$, the corresponding constants being included in the $K_i$. To preserve the logarithmic accuracy at the differential-distribution level, the N$^k$LL resummation must be supplemented by the constant coefficients $K_1,\ldots,K_k$.
We also introduce the resummation scale $\mu_Q\sim Q$, which parametrizes the ambiguity in the definition of the logarithmic variable $L$ and allows us to estimate the corresponding uncertainties due to subleading logarithmic terms.

The resummation coefficients are determined by matching the above expressions to the known results in the literature~\cite{Catani:1992ua,Catani:1998sf,Becher:2008cf,Hoang:2014wka,Almeida:2014uva}.
The only previously unknown ingredient at N\(^3\)LL was the three-loop constant of the \(C\)-parameter soft function, which encodes the finite, observable-dependent contribution from soft radiation at \(\mathcal O(\alpha_S^3)\) and enters the coefficient \(K_3\).
The inverse Laplace transformation in Eq.~\eqref{eq:resummation} is evaluated numerically using the Minimal Prescription~\cite{Catani:1996yz}. The integration contour $\Gamma$ is chosen to lie to the right of the perturbative
singularities and to the left of the Landau singularity, located at $N\sim N_L=\exp[1/(2b_0\alpha_S(\mu_R^2))]$.

The resummed result is consistently matched to the fixed-order calculation through $\mathcal O(\alpha_S^3)$~\cite{Huss:2025nlt,GehrmannDeRidder:2007hr}, thus including the complete NNLO corrections to three-jet production.
To enforce the unitarity constraint $R(C_{max}=1,\alpha_S)=1$,
we introduce a shift $N\to N+N_{c}$ in the
resummed form, with $N_{c}$ determined by
requiring the matched cumulative distribution to be
normalized to unity~\cite{Aglietti:2025pqa}.
This prescription introduces only power-suppressed
corrections at large $N$, preserving the logarithmic
accuracy in the two-jet limit.
Finally, the perturbative uncertainty is estimated from the envelope of the conventional seven-point variations of $\mu_R$ and $\mu_Q$ by factors of two around $Q$, with $1/2\leq\mu_R/\mu_Q\leq2$.

Our approach differs from the conventional momentum-space formulation, in which the Sudakov exponent is expanded around $N=6/C$ before inversion~\cite{Catani:1992ua,Becher:2008cf,Banfi:2014sua}. To make this difference explicit, we introduce $x=\ln(NC/6)$ and Taylor expand the exponent as
\begin{equation}
\mathcal F_N(\alpha_S)=
\sum_{j=0}^{\infty}c_j \,x^j\,,
\qquad
c_j=\frac{1}{j!}\,
\frac{\partial^j\mathcal F_N(\alpha_S)}{\partial(\ln N)^j}\bigg|_{N=6/C}\,.
\end{equation}
The corresponding inverse Laplace transform can be formally written, using $x^je^{\eta x}=\partial_\eta^je^{\eta x}$ and
$\int_\Gamma\frac{dN}{2\pi iN}\,e^{NC/6}\,(NC/6)^{\eta}=1/\Gamma(1-\eta)$, as~\cite{Almeida:2014uva}
\begin{equation}
\Sigma(C,\alpha_S)=
e^{c_0}
\exp\left[
\sum_{j=2}^{\infty}c_j\partial_\eta^j
\right]
\frac{1}{\Gamma(1-\eta)}
\bigg|_{\eta=c_1}.
\label{eq:mom}
\end{equation}
In the conventional approach, the derivative expansion is truncated according to the required logarithmic accuracy in momentum space, whereas the numerical Laplace inversion retains all terms generated by the resummed exponent. The logarithmic counting in Laplace and momentum space is therefore not equivalent: an N$^k$LL resummation in $N$ space generates, upon inversion, contributions beyond N$^k$LL accuracy in $C$ space, which are discarded in the conventional momentum-space truncation. These contributions can nevertheless have a significant numerical impact~\cite{Aglietti:2025pqa}.
Indeed, we find that the two prescriptions lead to sizeable differences also in the $C$ distribution, well beyond the uncertainty estimated from conventional scale variations. The inclusion of additional terms in the derivative expansion progressively reduces the difference, bringing the two results into agreement within 1\% for $C\geq0.06$ after four to six derivative orders. Closer to the peak, however, the convergence deteriorates.
As in our previous analysis of the thrust distribution~\cite{Aglietti:2025pqa}, we adopt the numerical inverse Laplace transform within our resummation formalism, since it preserves the contributions generated by the factorisation of multiple-emission kinematic constraints, without introducing an additional truncation in the inversion.

\begin{figure}[t]
\centering
\includegraphics[width=0.79\textwidth]{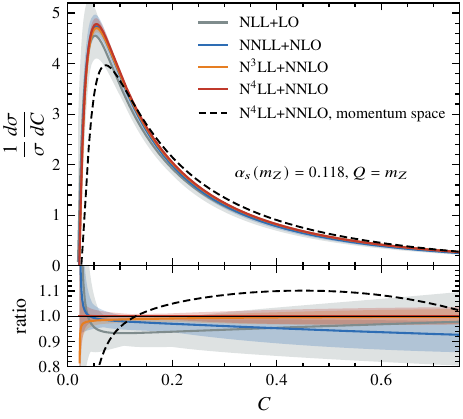}
\caption{Perturbative predictions: resummed result
matched to the fixed order at NLL+LO, NNLL+NLO, N$^3$LL+NNLO, and approximate N$^4$LL+NNLO accuracies in Laplace space (solid lines) and N$^4$LL+NNLO accuracy in momentum space (dashed line).
Uncertainty bands are obtained with the seven-point scale variations.
Lower panel: ratio to N$^4$LL+NNLO result in Laplace space.}
\label{fig:orders}
\end{figure}

Figure~\ref{fig:orders} shows the perturbative convergence of our results with
$\alpha_S(m_Z)=0.118$. We observe moderate differences at successive logarithmic orders
and residual scale uncertainties reduced to $1-3\%$  at N$^3$LL+NNLO over a broad kinematic range. Nevertheless, the conventional momentum-space prescription differs by up to $30\%$ near the Sudakov peak and by $5-10\%$ at intermediate $C$, well beyond the scale-variation bands. Below $C\simeq0.02$, the perturbative prediction becomes
negative, indicating the breakdown of the purely perturbative
description and the importance of non-perturbative effects
in this region.

The last missing ingredient for the complete N$^3$LL resummation of the $C$-parameter is the third-order constant coefficient $K_3$ in Eq.~\eqref{eq:cumulative}, which can be extracted from the soft function $\widetilde{S}(\ell,\mu)$~\cite{Hoang:2014wka,Bell:2018oqa} in Laplace space.
By the non-Abelian exponentiation theorem~\cite{Gatheral:1983cz,Frenkel:1984pz}, $\ln\widetilde{S}(\ell,\mu)$ receives contributions solely from connected eikonal diagrams, also known as \emph{webs},
\begin{equation}
 \ln\widetilde{S}(\ell,\mu)
 = W_{\incl}(\ell,\ep)
   + W_{\corr}(\ell,\ep)
   - \ln Z_S(\ell,\ep),
 \label{eq:def:lnS}
\end{equation}
where $\ell = -\ln(e^{\gamma_E}\mu\nu)$ and $\nu=N/Q$. $Z_S$ is the $\overline{\mathrm{MS}}$ operator renormalization constant. We determine $Z_S$ through N$^3$LO from the renormalization-group consistency of the two-jet factorization theorem~\cite{Becher:2008cf,Hoang:2014wka,Monni:2011gb} using the known quark jet~\cite{Becher:2006qw,Becher:2006mr,Bruser:2018rad,Banerjee:2018ozf} and hard~\cite{Moch:2005id,Gehrmann:2005pd,Baikov:2009bg,Gehrmann:2010ue} functions through three loops.

The inclusive sector $W_{\incl}$ collects the connected squared amplitudes induced by soft Wilson lines, weighted by the inclusive Laplace measure,
\begin{equation}
 W_{\incl}(\ell,\ep)
 = \sum_{n\ge 1,X} (Z_{a_S} a_S)^n
   \left[\int\dd\widetilde\Phi_X\,\mathcal{W}_X^{(n)}(u_i,v_i,\Omega_i,\ep)\right]
 \int_0^\infty\frac{\dd K^+\,\dd K^-}{(K^+K^-)^{1+n\ep}}\,
   e^{-\nu\mathbf{C}(K^\pm)},
 \label{eq:def:W:inc}
\end{equation}
where $a_S = \alpha_S/(4\pi)$ and $Z_{a_S}$ is the renormalization constant of the strong coupling.
The measurement function $\mathbf{C}(K^{\pm}) = K^+ K^- / (K^+ + K^-)$ encodes the $C$-parameter observable, evaluated here on the total momenta $K^{\pm} = \sum_{i} k^{\pm}_{i}$, where $k_i^\pm$ denote the light-cone components of the $i$-th parton along the back-to-back Wilson-line directions. Introducing the rescaled momentum fractions $u_i = k^+_i / K^+$ and $v_i = k^-_i / K^-$ completely factorizes the observable-dependent $(K^+,K^-)$ integral from the universal internal web kernels $\mathcal{W}_X^{(n)}$.
The former integrates directly via a change of variables, whereas the latter is fixed analytically through N$^3$LO from the finite Drell--Yan (DY) soft function~\cite{Anastasiou:2014vaa,Ahmed:2014cla,Catani:2014uta,Li:2014afw} and its renormalization constant $Z_{\DY}$ by suitably rearranging the bare webs and coupling counterterms.

The correction sector $W_{\corr}$ restores the observable constraint on individual real emissions:
\begin{align}
 W_{\corr}(\ell,\ep)
 &= \sum_{n\ge 2}\,(Z_{a_S} a_S)^n\sum_{X}
    \int\dd\widetilde\Phi_X\,\mathcal{W}_X^{(n)}(u_i,v_i,\Omega_i,\ep)\,
 \int_0^\infty\frac{\dd K^+\,\dd K^-}{(K^+K^-)^{1+n\ep}} \nonumber\\
 &\quad \times
    \Bigl[\prod_{i\in X} e^{-\nu\mathbf{C}(k^{\pm}_i)} - e^{-\nu\mathbf{C}(K^\pm)}\Bigr].
 \label{eq:def:W:dec}
\end{align}
This difference of Laplace measures eliminates the entire NLO correction as well as the real--virtual (RV) contribution at $\mathcal{O}(a_S^2)$.
At $\mathcal{O}(a_S^3)$, only the tree-level triple-real (RRR) and one-loop double-real (RRV) cuts survive, together with the product of the $\mathcal{O}(a_S^2)$ double-real (RR) contribution and the one-loop strong-coupling counterterm.
For RRR, the phase-space integration can diverge in three domains: (i)~\emph{Wilson-line region}, $k_i\parallel n,\nb$ at finite energy; (ii)~\emph{soft region}, $k_i^\mu\to 0$; and (iii)~\emph{mutually collinear region}, $s_{ij}\equiv 2k_i\cdot k_j\to 0$.
In region~(i), all eikonal poles cancel upon summing the diagrams within each connected web through N$^3$LO, as a consequence of color coherence and collinear factorization~\cite{Bassetto:1984ik,Feige:2014wja}.
In regions~(ii) and~(iii), simultaneous triple-soft, fixed-ratio double-soft, and triple-collinear limits are rendered integrable by Eq.~\eqref{eq:def:W:dec}, leaving only single-unresolved soft-gluon and pair-collinear limits (with two resolved partons) to be subtracted.
For the Abelian channel, such as the $q\bar q g$-cut contribution proportional to $\CF^2\TF\nf$, standard final--final dipoles~\cite{Catani:1996vz} suffice.
In the non-Abelian channels, however, the absence of recoil momentum in the eikonal Wilson lines means that a literal implementation of dipole terms can introduce spurious region-(i) poles into the subtraction counterterms.
To avoid this, we construct unmapped subtraction terms by generalizing the $g\to q\bar q$ dipole~\cite{Catani:1996vz} and FKS-type $g\to gg$ counterterms~\cite{Frixione:1995ms}, together with their soft--collinear overlaps, to the non-Abelian channels. Their explicit expressions are presented in a forthcoming paper. The subtracted RRR integrands can then be expanded in $\ep$ and integrated numerically via the \texttt{Cuba} library~\cite{Hahn:2004fe}. Combining these results with the subtraction terms integrated over the reduced phase space, the RRV cuts, and the product of the coupling counterterm and the RR contribution yields $W_{\corr}$. The required soft amplitudes RR~\cite{Catani:1999ss}, RRR~\cite{Catani:2019nqv,DelDuca:2022noh,Catani:2022hkb}, and RRV~\cite{Zhu:2020ftr,Catani:2021kcy,Czakon:2022dwk} have all been cross-checked against an independent calculation in \texttt{QGRAF}~\cite{Nogueira:1991ex} and \texttt{FORM}~\cite{Vermaseren:2000nd,Kuipers:2012rf,Ruijl:2017dtg,Davies:2026cci}.

Substituting $W_{\incl}(\ell,\ep)$ and $W_{\corr}(\ell,\ep)$ back into Eq.~\eqref{eq:def:lnS}, we find that all $\ep$-poles cancel exactly against the $Z_S$ predicted by factorization consistency through N$^3$LO, providing a nontrivial validation of our calculation.
Exponentiating to $\widetilde{S}$ at $\ell=0$, we reproduce the two-loop soft boundary of Refs.~\cite{Hoang:2014wka,Bell:2018oqa,Bennett:2025aaa}, and at $\mathcal{O}(\alpha_S^3)$ obtain for the first time
\begin{equation}
c_S^{(3)} = -5736.70(1.56) + 897.089(62)\,n_f - 47.7316\,n_f^2
           = -2444.55 \pm 1.74 \qquad (n_f = 5).
 \label{eq:cS3num}
\end{equation}
To further validate our implementation, we also substitute the thrust measurement function $\mathbf{T}(k^{\pm})=\min(k^+,k^-)$ for $\mathbf{C}(k^{\pm})$, finding numerical agreement with Refs.~\cite{Kelley:2011ng,Monni:2011gb,Baranowski:2024vxg} through N$^3$LO.
In Appendix~\ref{app:cang}, we extend our calculation to the three-loop soft boundaries and anomalous dimensions for both angularities~\cite{Berger:2003iw,Hornig:2009vb,Bell:2018gce,Bell:2018oqa} and $C$-angularities~\cite{Bennett:2025aaa,Byrne:2026gen} at $a\in[0,1)$.

A second singular limit in the $C$-parameter distribution arises at $C=3/4$, where the three-parton contribution ends abruptly. Higher-order soft radiation smooths this step but generates logarithms that diverge at any fixed order~\cite{Catani:1997xc}.
With $c=\tfrac83(C-\tfrac34)$, %
the first singular term above the shoulder is $\alpha_S^2/(2\pi)^2 A(3/4)[17/3\ln^2c+47/6\ln c]$, where $A(3/4)=7.6433$ is the leading-order coefficient of the step.

The Sudakov shoulder is governed by a partially integrated three-jet form factor, analogous to the two-jet form factor $\Sigma(C,\alpha_S)$.
The integration over the three-parton phase space naturally gives rise to a $1-\Sigma^{\rm sh}(c,\alpha_S)$ structure, where $\Sigma^{\rm sh}(c,\alpha_S)$ resums the logarithms associated with radiation around the symmetric three-jet configuration~\cite{Catani:1997xc}.

We write
$\Sigma^{\rm sh}(c,\alpha_S)=\exp[\widetilde Lg_1+g_2+\alpha_Sg_3]$,
with $\widetilde L=\ln[(2-c)/(2c)]$.
The NNLL resummation follows from the factorisation of soft and collinear radiation around the symmetric three-jet configuration~\cite{Arpino:2019ozn,Bhattacharya:2022dtm,Bhattacharya:2023qet,Schwartz:2026cps}.
We introduce a novel resummation formula with two hard coefficients for the distribution above
the shoulder,
\begin{equation}\label{eq:shoulder}
\frac{1}{\sigma}\frac{d\sigma}{dC}
=
H^{\rm sh}(\alpha_S)
\left[
1-K^{\rm sh}(\alpha_S)\Sigma^{\rm sh}(c,\alpha_S)\right]
+D^{\rm sh}(c,\alpha_S)\,,
\qquad C>\frac34.
\end{equation}
Here $H^{\rm sh}(\alpha_S)=\sum_{n=1}^{\infty}(\alpha_S/\pi)^n H_n^{\rm sh}$ is a normalization factor determining the height of the distribution at the shoulder, $K^{\rm sh}(\alpha_S)=1+\sum_{n=1}^{\infty}(\alpha_S/\pi)^n K_n^{\rm sh}$ is a matching coefficient, and $D^{\rm sh}(c,\alpha_S)=\sum_{n=2}^{\infty}(\alpha_S/\pi)^n D_n^{\rm sh}(c)$ is a regular remainder vanishing at $c=0$ ($D_n^{\rm sh}(0)=0$).

The two-coefficient structure allows us to independently
match the shoulder height and the logarithmically enhanced
contributions, while imposing $D^{\rm sh}(0,\alpha_S)=0$.
Since $\Sigma^{\rm sh}(c,\alpha_S)\to0$ as $c\to0$,
the distribution approaches $H^{\rm sh}(\alpha_S)$,
ensuring continuity across the shoulder by construction.
This avoids the residual discontinuity present in the
formulation of Ref.~\cite{Schwartz:2026cps}, while
reproducing the fixed-order expansion.
A similar two-coefficient structure was previously employed
for threshold spectra in semileptonic $B$ meson decays
~\cite{Aglietti:2005threshI}.
A more detailed study of the Sudakov shoulder resummation and its matching to fixed order will be presented elsewhere.

\begin{figure}[ht]
\centering
\includegraphics[width=0.79\textwidth]{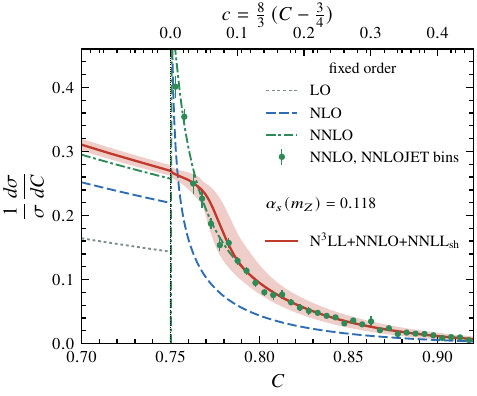}
\caption{The $C$-parameter distribution near the Sudakov shoulder.
The NLO and NNLO fixed-order predictions exhibit logarithmic
divergences as $C\to3/4^+$; fixed-order numerical results at $\mathcal O(\alpha_S^3)$~\cite{Huss:2025nlt,Gehrmann:2017xfb,Gehrmann-DeRidder:2004ttg,Gehrmann-DeRidder:2005alt,Gehrmann-DeRidder:2005svg,
Gehrmann-DeRidder:2005btv,Gehrmann-DeRidder:2007foh,Hagiwara:1988pp,Berends:1988yn,Bern:1997sc,
Garland:2001tf,Garland:2002ak,Gehrmann:2002zr,Gehrmann:2011ab,Buckley:2014ana} are shown as points. The N$^3$LL+NNLO prediction supplemented by NNLL Sudakov shoulder resummation is continuous at $C=3/4$ and smoothly matched to fixed order. The band represents the perturbative scale uncertainty, as in Fig.~\ref{fig:orders}. The upper axis shows the variable $c$. }
\label{fig:shoulder}
\end{figure}

Resummation is relevant only in the vicinity of the shoulder. We therefore smoothly match the resummed prediction to the fixed-order result using the switching prescription of Ref.~\cite{Catani:1992ua}. %
Figure~\ref{fig:shoulder} illustrates how the Sudakov resummation removes the fixed-order singularity and ensures continuity across the shoulder. The resummation coefficients are collected in Appendix~\ref{app:coef}.

We finally compare our predictions with the LEP and SLD measurements at the
$Z$ pole. %
Hadronisation effects are included through a Gaussian model
characterised by a width $\sigma_{\rm NP}$ and a
$C$-dependent shift $\delta_{\rm NP}r_C(C)$,
\begin{equation}\label{eq:np}
\frac{d\sigma_{\rm had}}{dC_h}
=\int_0^1 dC\,\frac{d\sigma}{dC}\,
\frac{1}{\sqrt{2\pi}\,\sigma_{\rm NP}}
\exp\left[
-\frac{(C_h-C-\delta_{\rm NP}r_C(C))^2}
{2\sigma_{\rm NP}^2}
\right],
\qquad
r_C(C)=\frac{\zeta_{\rm LO}(C)}{\zeta_{\rm LO}(0)}.
\end{equation}
The function $\zeta_{\rm LO}(C)$ describes the kinematic dependence
of the leading non-perturbative power correction, as estimated
from three-parton configurations supplemented by ultrasoft
radiation~\cite{Luisoni:2020efy,Caola:2021kzt,Caola:2022vea}. Beyond the shoulder it is frozen to $\zeta_{\rm LO}(\frac{3}{4})$.

Fixing $\alpha_S(m_Z)=0.118$, we determine the two
non-perturbative parameters from a fit to the data in
$0<C<3/4$. We obtain
\begin{equation}
\delta_{\rm NP}=0.0457\pm0.0005_{\rm exp}\pm0.0043_{\rm th},\qquad
\sigma_{\rm NP}=0.0203\pm0.0003_{\rm exp}\pm0.0005_{\rm th},
\label{eq:npfit}
\end{equation}
with $\chi^2/N_{\rm dof}=108/84\simeq 1.29$,
computed using experimental uncertainties only.

\begin{figure}[ht]
\centering
\includegraphics[width=0.79\textwidth]{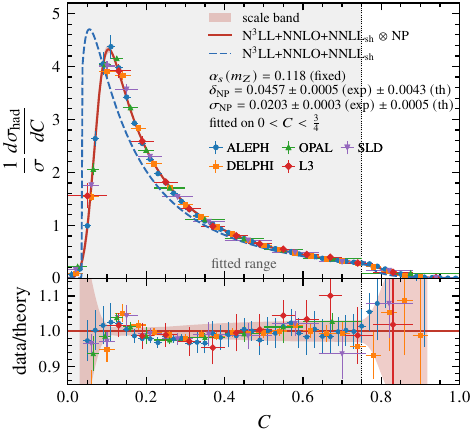}
\caption{Comparison of the N$^3$LL+NNLO prediction,
including NNLL resummation of the Sudakov shoulder and
the hadronisation model of Eq.~\eqref{eq:np}, with LEP
and SLD data at $Q=m_Z$.
The strong coupling is fixed at $\alpha_S(m_Z)=0.118$,
and the two non-perturbative parameters are fitted
in the region $0<C<3/4$.
The band represents perturbative uncertainties estimated through scale variations.
Lower panel: ratio of data to
N$^3$LL+NNLO$\otimes$NP result. }
\label{fig:hadron}
\end{figure}

\begin{figure}[ht]
\centering
\includegraphics[width=0.75\textwidth]{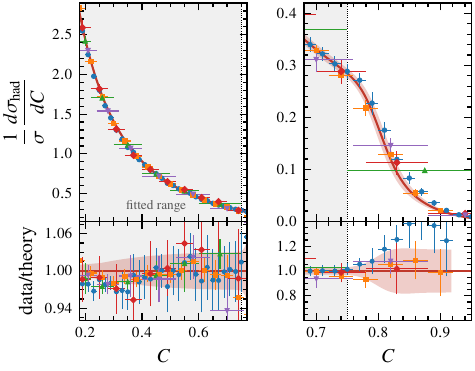}
\caption{The comparison of Fig.~\ref{fig:hadron},
enlarged in the fitted region (left) and around
the Sudakov shoulder (right).}
\label{fig:zoom}
\end{figure}

The first uncertainty is experimental, while the second estimates the perturbative uncertainty from the envelope of seven-point scale variations, with the non-perturbative parameters refitted for each scale choice.
The dominant non-perturbative effect is the shift $\delta_{\rm NP}$, while the smearing parameter $\sigma_{\rm NP}$ is considerably smaller. As shown in Fig.~\ref{fig:hadron}, non-perturbative hadronisation effects shift the peak by an amount corresponding
to approximately half of its hadron-level position.
The band in Fig.~\ref{fig:hadron} represents the corresponding perturbative uncertainty.
Our prediction provides an excellent description of the LEP and SLD data over the full kinematic range, from the two-jet peak through the Sudakov shoulder and beyond. In particular, the agreement extends to the region $C>3/4$, which is not included in the fit, as illustrated in Fig.~\ref{fig:zoom}.

Allowing also $\alpha_S$ to vary in the fit, we obtain
$\alpha_S(m_Z)=0.1171\pm0.0004_{\rm exp}\pm0.0020_{\rm th}$
at N$^3$LL+NNLO.
Again, the first uncertainty is experimental, while the second estimates
the perturbative uncertainty from scale variations.
The central value and theoretical uncertainty are determined
from the midpoint and half-width of the envelope of seven-point
scale variations, with the non-perturbative parameters refitted
for each scale choice.
We observe that the result is fully consistent with the world average.
A dedicated precision determination, including a more
comprehensive assessment of non-perturbative uncertainties,
is left for future studies.

We have completed the N$^3$LL resummation of the $C$-parameter distribution in direct QCD by computing the previously unknown three-loop soft constant. Our calculation separates the soft function into a contribution related to the known threshold soft function and a finite observable-dependent correction, providing a strategy applicable to other event shapes.

We have also introduced a novel resummation formula for the Sudakov shoulder at $C=3/4$, extending previous results to NNLL accuracy while ensuring continuity of the distribution by construction. Combined with the fixed-order calculation through $\mathcal O(\alpha_S^3)$, these results provide a high-precision perturbative prediction over a broad kinematic range. Successive improvements in logarithmic accuracy show good numerical convergence, with residual scale uncertainties at the few-percent level. Nevertheless, significant differences between numerical Laplace inversion and the conventional truncated momentum-space expansion reveal a source of theoretical uncertainty not captured by scale variations.

Finally, including a two-parameter model of hadronisation effects, we obtain excellent agreement with LEP and SLD data over the full kinematic range, using a value of $\alpha_S(m_Z)$ consistent with the world average. Our results provide a unified high-precision QCD description of the $C$-parameter distribution, from the two-jet limit through the Sudakov shoulder and beyond.

\newpage{}
\vspace{2cm}
\centerline{\bf Acknowledgments}
\vspace{.2cm}
We gratefully acknowledge insightful discussions with the late Stefano Catani on Sudakov shoulders over the years.\\
The work of J.M. is supported in part by the Swiss National Science Foundation (SNSF) under contract 200020 21936.

 ~\\

\printbibliography{}

\clearpage

\appendix
\setcounter{secnumdepth}{1}

\section{Resummation coefficients}\label{app:coef}
The explicit resummation coefficients in QCD, with
$n_f$ light flavours, are given below. Numerical values
refer to $n_f=5$:
\begin{align}
A_1&=\tfrac43,\qquad A_2=\tfrac{67}{9}-\tfrac{\pi^2}{3}-\tfrac{10}{27}n_f=2.303,\nonumber\\
A_3&=\tfrac{15503}{216}-\tfrac{67\pi^2}{18}+\tfrac{11\pi^4}{60}-33\zeta_3
+n_f\Big(\!-\tfrac{2381}{324}+\tfrac{5\pi^2}{27}+\tfrac{8}{9}\zeta_3\Big)+\tfrac{25}{243}n_f^2=-6.464,\nonumber\\
A_4&=\tfrac{4363501}{5184}-\tfrac{6643\pi^2}{144}-\tfrac{319\pi^4}{80}-\tfrac{2033\pi^6}{15120}
+\tfrac{7493}{24}\zeta_3+\tfrac{99\pi^2}{8}\zeta_3-6\zeta_3^2+\tfrac{3025}{12}\zeta_5
\nonumber\\
&+n_f\Big(\!-\tfrac{1892069}{15552}+\tfrac{1987\pi^2}{432}+\tfrac{253\pi^4}{360}-\tfrac{85759}{648}\zeta_3
-\tfrac{7\pi^2}{36}\zeta_3-\tfrac{125}{18}\zeta_5\Big)\nonumber\\
&+n_f^2\Big(\tfrac{167935}{46656}-\tfrac{47\pi^2}{648}-\tfrac{7\pi^4}{270}+\tfrac{1177}{108}\zeta_3\Big)
+n_f^3\Big(\tfrac{37}{4374}-\tfrac{20}{81}\zeta_3\Big)=61.975,\nonumber\\
B_1&=-2,\qquad B_2=-\tfrac{175}{12}+\tfrac{19\pi^2}{18}+\tfrac23\zeta_3+n_f\Big(\tfrac56-\tfrac{\pi^2}{27}\Big)=-1.025,\nonumber\\
B_3&=-\tfrac{18533}{108}+\tfrac{7277\pi^2}{432}-\tfrac{2341\pi^4}{1080}+\tfrac{8231}{27}\zeta_3-\tfrac{4\pi^2}{81}\zeta_3-\tfrac{155}{9}\zeta_5\nonumber\\
&+n_f\Big(\tfrac{2363}{108}-\tfrac{127\pi^2}{81}+\tfrac{19\pi^4}{162}-\tfrac{290}{9}\zeta_3\Big)
+n_f^2\Big(\!-\tfrac{175}{324}+\tfrac{29\pi^2}{972}+\tfrac{76}{81}\zeta_3\Big)=49.051,\nonumber\\
K_1&=-\tfrac53+2\gE-\tfrac43\gE^2+\tfrac{2\pi^2}{9}=1.237,\nonumber\\
K_2&=\tfrac{1}{3240}\Big[2880\gE^4-16920\gE^3+30\gE^2(4\pi^2-141)-90\gE(22\pi^2-405+24\zeta_3)\nonumber\\
&+4405\pi^2+457\pi^4-75(569+288\zeta_3)\Big]
+\tfrac{n_f}{162}\Big[60\gE^2+3\gE(2\pi^2-45)+10\pi^2\Big]=9.617.
\label{eq:coef}
\end{align}
The remaining coefficients are given numerically for $n_f=5$, with their dependence on the three-loop soft constant $c_S^{(3)}$ (defined in the $\alpha_S/(4\pi)$ normalization):
\begin{align}
K_3&=81.248+\tfrac{1}{64}c_S^{(3)}\simeq 43.05,\nonumber\\
B_4&=157.130-\tfrac{33-2n_f}{128}c_S^{(3)}\simeq 596.39,\nonumber\\
A_5&=455.576-\tfrac{(33-2n_f)^2}{768}c_S^{(3)} \simeq  2139.40.
\label{eq:coefnum}
\end{align}
The coefficient $A_5$ uses an estimate of the five-loop
cusp anomalous dimension~\cite{Herzog:2018kwj}.
The coefficients are assembled from the known cusp and
collinear anomalous dimensions and the hard, jet and soft
functions~\cite{Catani:1992ua,Becher:2008cf,
Hoang:2014wka,Bruser:2018rad,
vonManteuffel:2020vjv,Herzog:2018kwj},
supplemented by the three-loop soft constant
computed in this work.

For the Sudakov shoulder resummation in Eq.~\eqref{eq:shoulder}, we compute the coefficients required at NNLL accuracy using the factorization of soft and collinear radiation around the symmetric three-jet configuration~\cite{Arpino:2019ozn,Bhattacharya:2023qet,Schwartz:2026cps}.
The coefficients are

\begin{align}
A_1^{\rm sh}&=\tfrac{17}{6},\quad
A_2^{\rm sh}=10.859,\quad
A_3^{\rm sh}=360.741,\quad
B_1^{\rm sh}=-\tfrac{47}{12},\quad
B_2^{\rm sh}= 92.729.
\end{align}
The matching coefficients are determined by
\begin{equation}
H^{\rm sh}(\alpha_S)=
\lim_{C\to(3/4)^-}\frac{1}{\sigma}\frac{d\sigma}{dC},
\qquad
K^{\rm sh}(\alpha_S)=1-\frac{h(\alpha_S)}{H^{\rm sh}(\alpha_S)},
\end{equation}
where the function $h(\alpha_S)$ collects the non-logarithmic terms of the fixed-order distribution in the limit $C\to 3/4^+$ and is expanded as
$h(\alpha_S)=\left(\frac{\alpha_S}{\pi}\right)^2h_2
+\left(\frac{\alpha_S}{\pi}\right)^3h_3.$
We obtain $h_2=37.95$ analytically from the one-loop
cumulative distribution and $h_3=-264.9\pm10.3\pm227.9$
from the NNLO fixed-order result.
The first uncertainty on $h_3$ is statistical, while
the second estimates the dependence on the parametrization
of power-suppressed terms used in the extrapolation.
For $\alpha_S=0.118$ and central scales, we obtain
$H^{\rm sh}(\alpha_S)=0.2703$ and $K^{\rm sh}(\alpha_S)=0.8539$.
The resummed result is switched to fixed order at
$c=0.0412$ ($C=0.765$).

\section[Three-loop soft anomalous dimension and boundary constants for angularity and C-angularity]{Three-loop soft anomalous dimension and boundary constants for angularity and $C$-angularity}\label{app:cang}

Our calculation of the $C$-parameter soft function can be generalised to the standard thrust-axis angularities~\cite{Berger:2003iw,Hornig:2009vb,Bell:2018gce} and $C$-angularities~\cite{Bennett:2025aaa,Byrne:2026gen} for exponents $0\le a<1$.

For the inclusive sector $W_{\incl}$, switching from the $C$-parameter to angularities and $C$-angularities amounts to replacing the measurement function $\mathbf{C}$ in Eq.~\eqref{eq:def:W:inc} with
\begin{equation}
 \mathbf{T}_a(k^\pm)
 = \min(k^+,k^-)^{\frac{2-a}{2}}\max(k^+,k^-)^{\frac{a}{2}},
 \qquad
 \mathbf{C}_a(k^\pm)
 = \frac{(k^+k^-)^{\frac{2-a}{2}}}{(k^++k^-)^{1-a}}.
 \label{eq:f-ang-def}
\end{equation}
For $W_{\corr}$ at a generic value $a\ne 0$, however, the local single-unresolved subtraction alone is no longer sufficient to permit an immediate expansion in $\ep$, because integrating over the overall parent rapidity $Y\equiv\frac{1}{2}\ln(K^-/K^+)\in(-\infty,\infty)$ produces forward UV divergences as $Y\to\pm\infty$. To regulate these divergences, based on \cite{Bell:2018oqa,Bennett:2025aaa,Byrne:2026gen}, we introduce a second class of subtractions for the integrated Laplace measure difference,
\begin{align}
 \mathcal D_f(x;u,v)
 &= -\frac{x}{\nu^x\,\Gamma(1-x)}
   \int_0^\infty\frac{\dd\Lambda}{\Lambda^{1+x}}
   \int_{-\infty}^\infty\dd Y\,\left[e^{-\nu\Lambda m_f(Y;u,v)}-e^{-\nu\Lambda m_{K,f}(Y)}\right] \nonumber\\
 &= \sum_{\sigma=\pm}\int_0^\infty\dd Y\,\Bigl[\bigl(m_f(\sigma Y;u,v)^x-m_{K,f}(\sigma Y)^x\bigr)
    - e^{-(1-a)xY}\bigl(M_\sigma(u,v)^x-1\bigr)\Bigr] \nonumber\\
 &\quad + \frac{1}{(1-a)x}\Bigl[\bigl(M_+(u,v)^x-1\bigr) + \bigl(M_-(u,v)^x-1\bigr)\Bigr],
 \label{eq:scale-boost-int}
\end{align}
where $\Lambda=\sqrt{K^+K^-}$ and $x = 2n\ep$, with $n$ the order in $a_S$.  The subscript $f$ labels the observable. For angularity, the unit-parent measurement profiles read
\begin{align}
 m_\tau(Y;u,v)
 &= \sum_{i=1}^m \min(u_i e^{-Y},v_i e^Y)^{\frac{2-a}{2}}
                \max(u_i e^{-Y},v_i e^Y)^{\frac{a}{2}}, \quad
 m_{K,\tau}(Y) = e^{-(1-a)|Y|},
\end{align}
whereas for $C$-angularity we have
\begin{align}
 m_C(Y;u,v)
 &= \sum_{i=1}^m \frac{(u_i v_i)^{\frac{2-a}{2}}}{(u_i e^{-Y}+v_i e^Y)^{1-a}}, \quad
 m_{K,C}(Y) = \frac{1}{(e^{-Y}+e^Y)^{1-a}}.
 \label{eq:mf-profiles}
\end{align}
The observable-independent forward asymptotes are
\begin{equation}
 M_+(u,v) \equiv \sum_{i=1}^m u_i^{\frac{2-a}{2}} v_i^{\frac{a}{2}}, \quad
 M_-(u,v) \equiv \sum_{i=1}^m v_i^{\frac{2-a}{2}} u_i^{\frac{a}{2}}.
 \label{eq:Mpm-def}
\end{equation}
Combining Eq.~\eqref{eq:scale-boost-int} with the local IRC subtraction allows us to expand $W_{\corr}$ in Eq.~\eqref{eq:def:W:dec} in $\ep$ and evaluate the resulting four-dimensional phase-space integrals numerically via Monte Carlo   integration. Adding $W_{\incl}$ then yields the $\overline{\mathrm{MS}}$ counterterm $Z_S$, from which we extract the soft anomalous dimension and boundary constants.

In Tables~\ref{tab:def:angualrity:3l} and~\ref{tab:def:C-angualrity:3l}, we present the numerical results for both angularity and $C$-angularity, decomposed by color structure:
\begin{align}
 c_3=\CF\left[
 \CA^2\,c_3\Big|_{C_A^2}+\CA\TF n_f\,c_3\Big|_{C_AT_Fn_f}
 +\CF\TF n_f\,c_3\Big|_{C_FT_Fn_f}
 +(\TF n_f)^2\,c_3\Big|_{T_F^2n_f^2}\right],
\end{align}
Here we utilized the perturbative expansion $\ln\widetilde S(0,\mu)=a_S c_1+a_S^2c_2+a_S^3c_3+\mathcal O(a_S^4)$, which exponentiates to $\widetilde S(0,\mu)=c_S^{(0)}+a_Sc_S^{(1)}+a_S^2c_S^{(2)}+a_S^3c_S^{(3)}+\mathcal O(a_S^4)$. By factorization consistency, $\ln\widetilde S(\ell,\mu)$ obeys the same evolution equation for both angularity and $C$-angularity,
\begin{align}
 \frac{\dd\ln\widetilde S(\ell,\mu)}{\dd\ln\mu}
   &=\frac{4}{1-a}\,\Gamma_{\mathrm{cusp}}(a_S)\ell+2\gamma_S(a,a_S),
\end{align}
where $\Gamma_{\mathrm{cusp}}$ is the cusp anomalous dimension and the soft anomalous dimension is expanded as $\gamma_S(a,a_S)=a_S\gamma_S^{(0)}(a)+a_S^2\gamma_S^{(1)}(a)+a_S^3\gamma_S^{(2)}(a)+\mathcal O(a_S^4)$. At third order, we apply the color decomposition
\begin{align}
\gamma_S^{(2)}=\CF\left[
   \CA^2\,\gamma_S^{(2)} \Big|_{C_A^2}
 +\CA\TF n_f\,\gamma_S^{(2)} \Big|_{C_AT_Fn_f}
 +\CF\TF n_f\,\gamma_S^{(2)} \Big|_{C_FT_Fn_f}
 +(\TF n_f)^2\,\gamma_S^{(2)} \Big|_{T_F^2n_f^2}\right].\nonumber
\end{align}

In Tables~\ref{tab:def:angualrity:3l} and~\ref{tab:def:C-angualrity:3l}, MC standard errors are quoted in parentheses, except for the leading-flavor column and the $a=0$ anomalous-dimension row, which are obtained from analytic closed forms and are therefore deterministic. At $a=0$, angularity and $C$-angularity reduce to thrust and the $C$-parameter, respectively. For thrust at $n_f=5$, our result agrees with the published value~\cite{Baranowski:2024vxg} within one MC standard error.

\begin{table}[htbp]
\centering
\caption{Three-loop soft anomalous dimension and boundary terms for angularity.}
\label{tab:def:angualrity:3l}
\vspace{2ex}
\small
\renewcommand{\arraystretch}{1.35}
\begin{tabular}{@{}lrrrrr@{}}
\toprule
$a$ & ${\gamma_S^{(2)}}|_{C_A^2}$ & $|_{C_AT_Fn_f}$ & $|_{C_FT_Fn_f}$ & $|_{T_F^2n_f^2}$ & ${\gamma_S^{(2)}}$, $n_f=5$\\
\midrule
$0$        & $90.98719$      & $-43.29174$     & $-2.25870$    & $1.215411$  & $659.019$\\
$\tfrac14$ & $115.764(34)$   & $-77.753(75)$   & $4.8558(11)$  & $0.354370$  & $636.17(86)$\\
$\tfrac12$ & $168.009(60)$   & $-137.72(13)$   & $15.1962(21)$ & $-0.856505$ & $699.3(1.5)$\\
$\tfrac34$ & $329.886(63)$   & $-299.90(48)$   & $39.5122(49)$ & $-3.411676$ & $1106.8(4.8)$\\
\midrule
$a$ & $c_3|_{C_A^2}$ & $|_{C_AT_Fn_f}$ & $|_{C_FT_Fn_f}$ & $|_{T_F^2n_f^2}$ & $c_S^{(3)}$, $n_f=5$\\
\midrule
$0$        & $-753.92(14)$   & $839.744(29)$   & $69.004(66)$  & $-206.252843$ & $-1370.87(1.73)$\\
$\tfrac14$ & $-942.23(16)$   & $1104.431(38)$  & $90.143(27)$  & $-280.278500$ & $-1158.41(2.06)$\\
$\tfrac12$ & $-1353.83(24)$  & $1630.325(63)$  & $135.394(18)$ & $-424.342612$ & $-1617.38(3.15)$\\
$\tfrac34$ & $-2641.04(50)$  & $3218.17(14)$   & $272.873(35)$ & $-852.007766$ & $-12937.28(6.43)$\\
\bottomrule
\end{tabular}
\end{table}

\begin{table}[htbp]
\centering
\caption{Three-loop soft boundary terms for $C$-angularity.}
\label{tab:def:C-angualrity:3l}
\vspace{2ex}
\small
\renewcommand{\arraystretch}{1.35}
\begin{tabular}{@{}lrrrrr@{}}
\toprule
$a$ & $c_3|_{C_A^2}$ & $|_{C_AT_Fn_f}$ & $|_{C_FT_Fn_f}$ & $|_{T_F^2n_f^2}$ & $c_S^{(3)}$, $n_f=5$\\
\midrule
$0$        & $-561.66(13)$   & $452.576(30)$   & $135.085(18)$ & $-143.194832$ & $-2444.55(1.74)$\\
$\tfrac14$ & $-792.96(15)$   & $829.297(38)$   & $127.787(24)$ & $-236.459471$ & $-1727.44(1.96)$\\
$\tfrac12$ & $-1240.05(23)$  & $1445.178(63)$  & $152.901(25)$ & $-394.636576$ & $-1518.56(3.01)$\\
$\tfrac34$ & $-2571.29(49)$  & $3118.71(14)$   & $277.978(62)$ & $-835.497887$ & $-11276.18(6.35)$\\
\bottomrule
\end{tabular}
\end{table}

\end{document}